\documentclass[twocolumn,amsmath]{aastex702}
\usepackage{etoolbox,orcidlink}

\makeatletter
\patchcmd{\new@author@def}
  {\href{http://orcid.org/#1}{#2\protect\IfFileExists{orcid-ID.png}{\hskip2pt\protect\includegraphics[width=9pt]{orcid-ID.png}}{}}}
  {#2\,\protect\orcidlink{#1}}
  {}
  {\PackageError{dwd-author-notes}{AASTeX ORCID formatting could not be updated}{Check the author formatting for the installed AASTeX version.}}
\patchcmd{\new@author@def}
  {\href{http://orcid.org/#1}{#2\protect\IfFileExists{orcid-ID.png}{\hskip2pt\protect\includegraphics[width=9pt]{orcid-ID.png}}{}}}
  {#2\,\protect\orcidlink{#1}}
  {}
  {\PackageError{dwd-author-notes}{AASTeX ORCID formatting could not be updated}{Check the author formatting for the installed AASTeX version.}}
\makeatother

\shorttitle{Probing Companions to Double White Dwarfs}
\shortauthors{Wu et al.}

\begin{document}
\title{Constraining Potential Third Bodies around Double White Dwarfs with Electromagnetic and Future Gravitational-Wave Observations}

\author[orcid=0000-0002-9672-8711]{Jie Wu}
\affiliation{College of Physics, Chongqing University, Chongqing 401331, China}
\email{wujie3375@gmail.com}

\author[orcid=0009-0008-7077-8105]{Yao Xiao}
\affiliation{South-Western Institute for Astronomy Research, Yunnan University, Kunming 650500, China}
\email{rockylowkey777@gmail.com}

\author[orcid=0009-0006-7476-7636]{Mengfei Sun}
\affiliation{College of Physics, Chongqing University, Chongqing 401331, China}
\email{sunmengfei22@gmail.com}

\author[orcid=0000-0001-8538-3714]{Jin Li}
\altaffiliation{E-mail: \href{mailto:cqujinli1983@cqu.edu.cn}{\textcolor{black}{cqujinli1983@cqu.edu.cn}}}
\affiliation{College of Physics, Chongqing University, Chongqing 401331, China}
\affiliation{Department of Physics and Chongqing Key Laboratory for Strongly Coupled Physics, Chongqing University, Chongqing 401331, China}
\email{cqujinli1983@cqu.edu.cn}

\begin{abstract}
A third body can cause a double white dwarf (DWD) to move along the line of sight, shifting its eclipse arrival times, changing its systemic radial velocity, and modulating its gravitational-wave (GW) phase.
We use archival eclipse timings and radial velocities to constrain the orbits of potential companions to six detached DWDs.
The electromagnetic (EM) data alone slightly favor the isolated-binary model for all six systems.
For outer periods near 2~yr, the 95\% upper limits on the delay semi-amplitude range from 14 to 27~s across the three eclipsing binaries.
We then combine the archival measurements with four years of simulated space-based GW data.
For each system, the injected orbit is consistent with the eclipse times or radial velocities used in the fit.
The outer period and delay semi-amplitude are 2~yr and 10~s, respectively.
For this injection, adding LISA data yields strong Bayesian evidence for a companion in all three eclipsing binaries.
Including Taiji and TianQin strengthens the evidence in each case, raising the log Bayes factor for J1539 from about 143 to 578.
For the three systems studied through radial velocities, neither detector configuration yields clear evidence for the injected companion.
Even so, adding the full network to the EM data for J0935 narrows the central 68\% credible intervals for inclination and chirp mass by about 87\% and 93\%, respectively.
Future GW observations could therefore reveal companions still allowed by current EM data and improve measurements of the inner binary even when the evidence for a companion remains weak.
\end{abstract}


\section{Introduction}
\label{sec:introduction}

The evolution of low- and intermediate-mass stellar binaries can produce double white dwarfs (DWDs)~\citep{Lamberts2019LISADWDPopulation}.
During common-envelope evolution, drag from the surrounding gas can substantially reduce the orbital separation of the two stars~\citep{Ivanova2013CommonEnvelope}.
So far, electromagnetic (EM) observations have identified a number of detached systems with minute-scale orbital periods~\citep{Burdge2019OrbitalDecay,Brown2020DoubleHeliumBinary}.
These systems can be characterized using eclipse timing or spectroscopic radial velocities (RVs).
Alongside their electromagnetic emission, the orbiting white dwarfs produce a continuous gravitational-wave (GW) signal.
Future space-based observatories are expected to detect some of these binaries in the millihertz band~\citep{Korol2017DetachedDWDDetection,Kupfer2024GaiaAstrometry}.

Observations of WD~1704+481 and SDSS~J1257+5428 have revealed close DWDs with distant white dwarf companions~\citep{Maxted2000TripleDegenerate,ArosBunster2025TripleWhiteDwarf}.
Before the white dwarfs form, a distant stellar companion can drive long-term changes in the eccentricity of the inner binary and affect when the two stars begin to interact~\citep{Rajamuthukumar2025TripleEvolution}.
The evolution of the inner binary can in turn affect the survival of planets orbiting both stars.
Mass loss during common-envelope evolution can widen a planet's orbit or even unbind it from the binary~\citep{Kostov2016CircumbinaryPlanets}.
It remains unclear whether planets around DWDs are first-generation planets that survived this process or second-generation planets that formed from the ejected material~\citep{Columba2023PlanetSurvival,Ledda2023SecondGenerationPlanets}.
Constraints on the masses and orbits of such companions could help test these formation scenarios.

Even if a third body is too faint to detect directly, its gravitational influence on the DWD can leave measurable signatures in both EM and GW signals~\citep{Tamanini2019GravitationalWaveExoplanets}.
If a third body is present, the DWD orbits the center of mass of the triple system.
The binary's line-of-sight velocity on the outer orbit adds a slowly varying offset to the measured RV of the visible white dwarf~\citep{Triaud2022Kepler16RadialVelocities}.
As the binary moves toward or away from the observer, the light-travel time changes.
The measured eclipse times can therefore be earlier or later than predicted by the binary ephemeris~\citep{Irwin1952LightTimeOrbit,Borkovits2016KeplerTriples}.
The same delay modulates the observed GW phase, and measuring this modulation could reveal a third body~\citep{Seto2008CircumbinaryPlanets}.

Measuring this phase modulation requires a well-resolved GW signal from the DWD.
Population models predict that tens of millions of Galactic DWDs emit GWs in the LISA band~\citep{Lamberts2019LISADWDPopulation,Rajamuthukumar2025TripleEvolution}.
For most of these binaries, the GW frequency changes slowly over the observing period~\citep{Ebadi2025GalacticAccelerometers}.
The unresolved signals overlap to form a Galactic confusion foreground~\citep{Robson2019LISASensitivity}.
Space-based GW detectors such as LISA, Taiji, and TianQin are expected to resolve some of these binaries individually~\citep{Colpi2024LISADefinitionStudy,Luo2021TaijiOverview,Luo2016TianQinConcept}.
Combining data from multiple detectors can improve the precision of parameter estimates for individually resolved binaries~\citep{Zhang2022GalacticBinaryNetworks,Wu2023GalacticConfusionForeground}.

For a DWD with a resolved GW signal, the prospects for detecting a third body depend on its mass and orbit.
\citet{Tamanini2019GravitationalWaveExoplanets} showed that LISA could detect giant planets around some DWDs through the orbital motion they induce in the binary.
For the eclipsing binary ZTF J1539+5027, \citet{Danielski2019CircumbinaryCompanions} tested companion masses of 1 and 13 Jupiter masses at a fixed separation of 1~au.
For the assumed edge-on orbit, only the more massive companion met their detection criterion.
Extending these forecasts to several detached DWDs identified through EM observations, \citet{Kang2021LISATaijiExoplanets} used Fisher matrices to estimate the range of planetary masses and orbital separations accessible to LISA and Taiji separately.

Identifying a companion in GW data also requires distinguishing its orbital signature from the intrinsic evolution of the binary~\citep{Robson2018HierarchicalStellarSystems,Wu2026AGNDisk}.
When observations cover only a small fraction of the outer orbit, the acceleration of the DWD can produce a frequency drift that resembles an intrinsic GW chirp.
\citet{Katz2022BayesianCompanionCharacterisation} used Bayesian model comparison to search for companions in simulated LISA data.
In their simulations, outer periods longer than half the observing time were generally less well constrained.
Using ZTF J2243+5242 as a model for a nearby DWD, \citet{McGrath2026MultimessengerExoplanets} showed how infrared excess or astrometric motion could confirm a planet candidate identified in future LISA data.
For DWDs with measured eclipse times or RVs, existing EM data already constrain the range of possible companion orbits.
Which of the remaining orbits could produce a detectable modulation of the GW phase?

Building on our previous studies of resolvable Galactic binaries and the effects of source motion on GW signals~\citep{Wu2023GalacticConfusionForeground,Wu2026KerrBlackHole,Wu2026GlobularClusters}, we investigate potential companions to six detached DWDs.
Archival eclipse times for three systems and radial velocities for the other three constrain the companion orbits allowed by existing observations.
The companion injections share the same outer period and delay semi-amplitude, and each orbit is consistent with the measurements for its system.
We compare the log Bayes factor from the archival EM data alone with that obtained after adding four years of simulated GW data from LISA alone or from the LISA, Taiji, and TianQin network.
The analysis also examines how much the GW amplitude can tighten EM constraints on the inner binary when the companion leaves only a weak signature in the GW phase.

This paper is organized as follows.
Section~\ref{sec:observations} describes the target binaries, their archival EM data, and the assumed GW observing schedules.
In Sec.~\ref{sec:model_inference}, we present the orbital and signal models and the Bayesian inference method.
Section~\ref{sec:results} reports the orbital constraints and examines the conditions under which a companion can be identified.
In Sec.~\ref{sec:discussion}, we discuss the implications for target selection and outline future work.
Throughout this paper, we use geometric units with $c=G=1$, where $c$ is the speed of light and $G$ is the gravitational constant.

\section[Targets and Observations]{Targets and Observations}
\label{sec:observations}

We study the six detached DWDs listed in Table~\ref{tab:targets}, all of which have archival EM measurements at multiple epochs.
For three systems, eclipse times trace the orbital phase, while for the other three, spectroscopic RVs trace the motion of the visible white dwarf along the line of sight.
We use these time series to constrain any reflex motion of the inner binary induced by a third body.
Photometry, spectroscopy, and astrometry provide additional constraints on the properties of the inner binary.
The short orbital periods of all six systems also place their GW emission in the millihertz band, allowing us to assess what four years of space-based GW observations could add to the existing EM constraints.

\begin{figure}[ht!]
  \centering
  \includegraphics[width=\columnwidth]{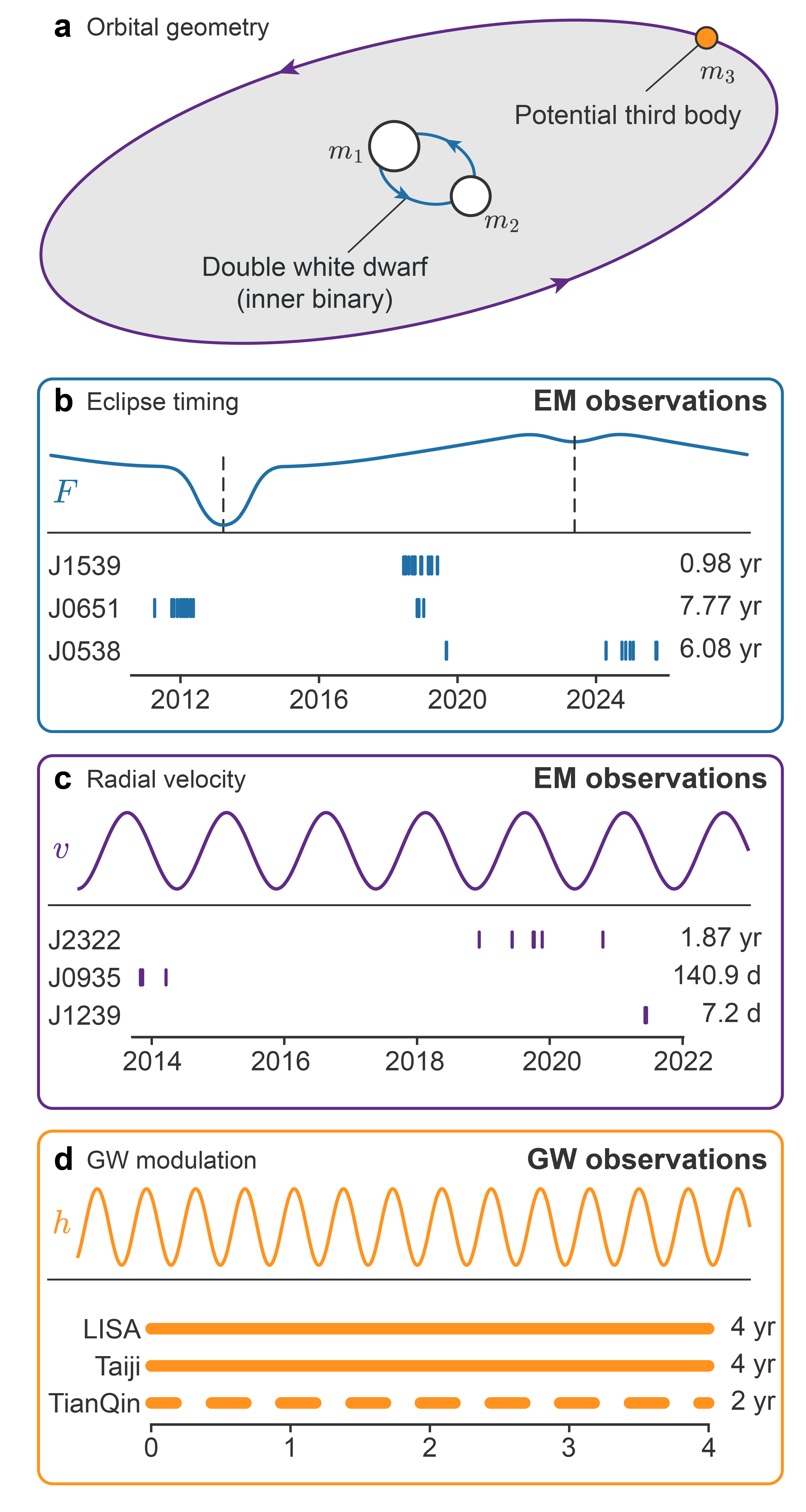}
  \caption{Orbital geometry and observing windows for the DWD sample. (a) shows the inner binary and a potential third body. (b) illustrates the relative flux $F$ during primary and secondary eclipses and marks the dates of the timing measurements. (c) shows how the line-of-sight velocity $v$ of the visible white dwarf varies over the inner orbit and marks the dates of the spectroscopic observations. The values on the right in (b) and (c) give the time between the first and last measurements of each binary. (d) illustrates the GW strain $h$ and shows the observing windows in years from the start of the forecast. The orange segments indicate observing time, which totals approximately two years for TianQin.}
  \label{fig:observations}
\end{figure}

\begin{table}[ht!]
  \caption{Archival EM Data and GW Forecasts}
  \label{tab:targets}
  \centering
  \renewcommand{\arraystretch}{1.2}
  \footnotesize\setlength{\tabcolsep}{1.3pt}
  \begin{tabular*}{\columnwidth}{@{\extracolsep{\fill}}cc l cc@{}}
    \hline
    DWD & $N$ & EM Data Source & $f_{\rm ref}$ [mHz] & LISA SNR \\
    \hline
    J1539+5027 & 98  & Published timings, GTC & 4.822 & 86.7 \\
    J0651+2844 & 58  & Published timings, GTC & 2.614 & 80.4 \\
    J0538+1953 & 11  & CMO timings, GTC       & 2.308 & 81.6 \\
    J2322+0509 & 202 & Published RVs, Keck    & 1.665 & 32.5 \\
    J0935+4411 & 59  & ELM Survey VIII        & 1.660 & 21.7 \\
    J1239$-$2041 & 22  & ELM Survey IX          & 1.481 & 17.7 \\
    \hline
  \end{tabular*}\par
  {\raggedright
   \tablecomments{The count $N$ gives the number of eclipse times in the first three rows and RV measurements in the last three. The last two columns give the reference GW frequency $f_{\rm ref}$ and the expected four-year LISA signal-to-noise ratio~(SNR).}
  }
\end{table}

For the eclipsing binaries in Fig.~\ref{fig:observations} (b), a fit to the eclipse profile gives the time of mid-eclipse and its uncertainty.
The timing residual $O-C$ is the observed mid-eclipse time minus the time predicted for the same eclipse by a reference ephemeris.
Changes in the inner orbital period can contribute to this residual.
In the geometry shown in Fig.~\ref{fig:observations} (a), the motion of the inner binary along the line of sight also changes the light-travel time and hence the observed eclipse times.
The timing data comprise 167 eclipse times for J1539, J0651, and J0538.
For J1539, we combine 24 published eclipse timings with 74 primary eclipse times measured from six archival HiPERCAM light curves obtained with the Gran Telescopio Canarias (GTC)~\citep{Burdge2019OrbitalDecay,Burdge2020UltracompactBinaries,Dhillon2021HiPERCAM}.
The GTC data also provide 43 eclipse times for J0651, supplementing the 15 published by \citet{Hermes2012RapidOrbitalDecay}.
For J0538, we measure three primary eclipse times from archival HiPERCAM light curves, extending the baseline to epochs earlier than the eight timings reported by \citet{Antipin2025OrbitalDecay} from the Caucasian Mountain Observatory (CMO).
The 98 eclipse times used in the fit for J1539 span less than a year, whereas the 11 for J0538 span more than six years.

The line-of-sight motion that changes the eclipse times would also produce a slow variation in the systemic velocity of a spectroscopic binary.
Superimposed on this variation is the faster RV modulation illustrated in Fig.~\ref{fig:observations} (c), which arises from the motion of the visible white dwarf around the inner orbit.
The spectroscopic data comprise 283 RV measurements for J2322, J0935, and J1239.
For J2322, we combine 74 published RVs with velocities measured from archival spectra obtained with the Low-Resolution Imaging Spectrograph (LRIS) on Keck I~\citep{Brown2020DoubleHeliumBinary,Barrientos2025LISASources}.
The archival spectra contribute 83 RV measurements from the blue arm and 45 from the red arm, with some overlap in their time coverage.
The Extremely Low Mass (ELM) Survey provides 59 RVs for J0935 and 22 for J1239~\citep{Brown2020ELMBinaries,Brown2022ELMSample}.
The 22 RVs used here trace the inner orbit of J1239 on three observing dates spanning 7.2~d and thus sample only a short arc of any outer orbit with a period of years.

Other EM measurements constrain the masses, inclinations, and distances of the inner binaries.
For J1539, we use the \textit{Gaia} DR3 parallax in the distance likelihood~\citep{GaiaCollaboration2016GaiaMission,GaiaCollaboration2023GaiaDR3,Kupfer2024GaiaAstrometry}.
We constrain its inclination by fitting the eclipse profile in the JWST/NIRCam F070W light curve obtained in 2023 February~\citep{Shaw2025JWSTClock}.
The primary mass estimate combines the effective temperature and surface gravity measured from Keck spectra~\citep{Burdge2019OrbitalDecay} with white dwarf cooling models~\citep{Bedard2020WhiteDwarfCooling}.
For J0651, the published eclipse model constrains the mass of the spectroscopically visible white dwarf and the orbital inclination, while spectroscopy gives the RV semi-amplitude of that star~\citep{Hermes2012RapidOrbitalDecay}.
The eclipse model for J0538 constrains both component masses and the inclination~\citep{Burdge2020UltracompactBinaries}.
We use \textit{Gaia} DR3 parallaxes to constrain the distances of J0651 and J0538~\citep{Kupfer2024GaiaAstrometry}.

For J2322, we adopt the published constraints on the component masses and distance~\citep{Barrientos2025LISASources}.
The distance estimate already incorporates the parallax, and we use the individual RVs together with the component masses to constrain the inclination.
For J0935, we adopt estimates of the visible white dwarf's mass and the distance to the binary based on white dwarf atmosphere and mass--radius models~\citep{Kilic2014VerificationSource}.
Light from a neighboring M dwarf blends with that of J0935~\citep{Kilic2014VerificationSource}, so we omit the \textit{Gaia} single-source parallax when constraining the distance to J0935.
For J1239, we extract a relative light curve from 161 $g$-band exposures obtained with the Gemini Multi-Object Spectrograph (GMOS) on Gemini South over 66~min~\citep{Brown2022ELMSample}.
The joint fit uses this light curve and the individual RVs directly.
The published estimates of the unseen white dwarf's mass and the inner orbital inclination serve only as comparisons.

LISA, Taiji, and TianQin can observe GWs in the millihertz band where these binaries emit.
All three use triangular constellations, but their spacecraft follow different orbits.
LISA trails Earth and Taiji leads Earth in their respective heliocentric orbits, with arm lengths of $2.5\times10^6$ and $3.0\times10^6$~km~\citep{Colpi2024LISADefinitionStudy,Luo2021TaijiOverview}.
TianQin uses high Earth orbits with an arm length of about $1.7\times10^5$~km and a constellation normal directed toward J0806~\citep{Luo2016TianQinConcept}.
Following the TianQin mission design, we alternate three months of observation with three months off in our simulations~\citep{Luo2016TianQinConcept,Huang2020TianQinGalacticBinaries}.
Over the four-year baseline in Fig.~\ref{fig:observations} (d), our forecast assumes continuous coverage by LISA and Taiji and approximately two years of accumulated observing time for TianQin.
The network forecast adds simulated Taiji and TianQin observations to the same archival EM measurements and simulated LISA data used in the single-detector analysis.

\section{Model and Inference}
\label{sec:model_inference}

\subsection{Outer Orbit}

\begin{figure}[ht!]
 \centering
 \includegraphics[width=\columnwidth]{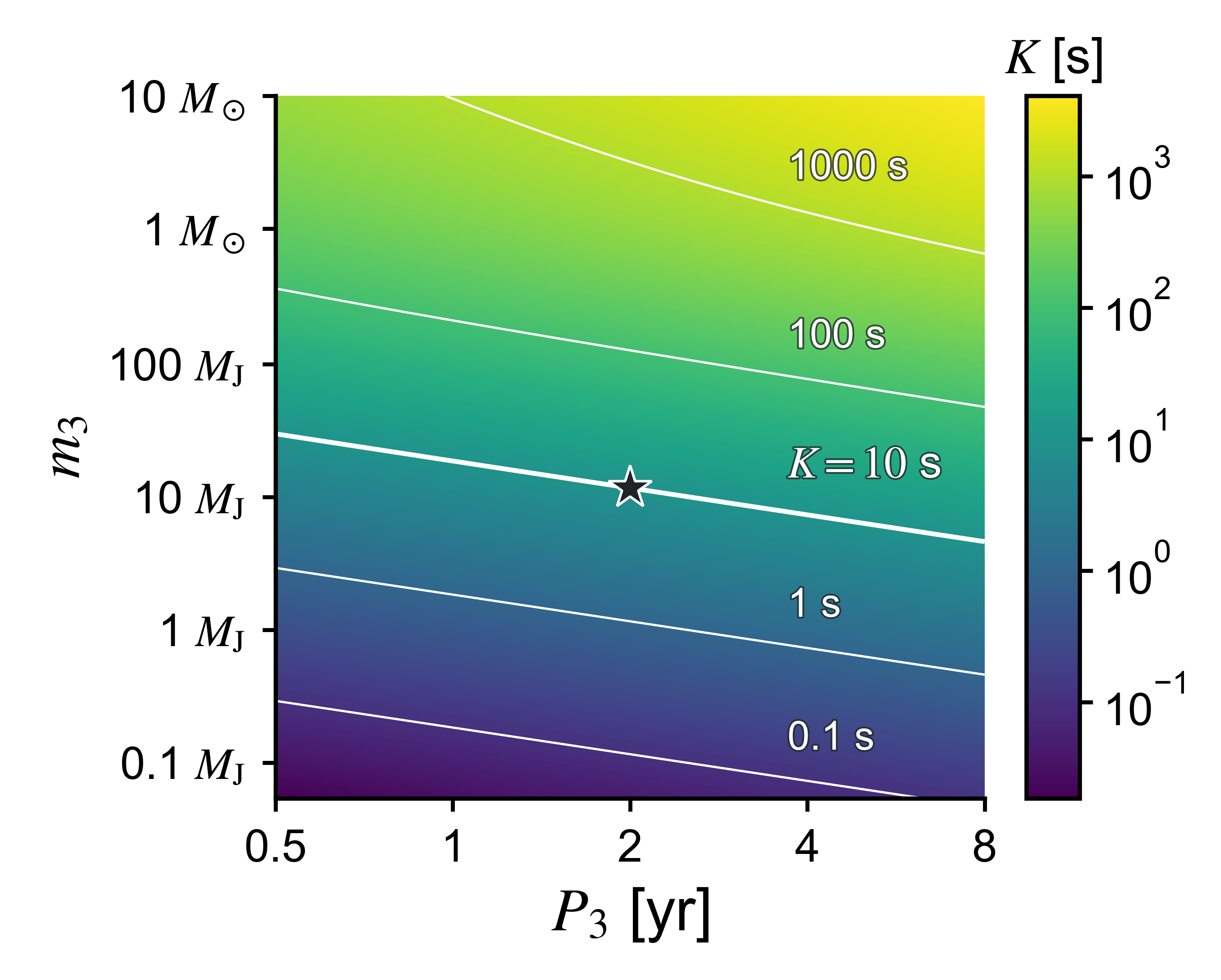}
 \caption{Light-travel time semi-amplitude for an edge-on outer orbit around J1539, adopting a total DWD mass of $0.82\,M_\odot$. Color gives $K$ as a function of outer period and companion mass, and the white curves mark constant $K$. The star marks the injection with $P_3=2\,\mathrm{yr}$ and $K=10\,\mathrm{s}$.}
 \label{fig:delay_mass}
\end{figure}

A distant companion causes the DWD barycenter to move along the line of sight, varying the travel time of both light and GWs.
We treat the DWD as a clock whose barycenter follows a circular outer orbit and neglect direct tidal perturbations of the inner orbit by the companion.
For white dwarf masses $m_1\geq m_2$ and companion mass $m_3$, the light-travel time delay has semi-amplitude~\citep{Irwin1952LightTimeOrbit,Tamanini2019GravitationalWaveExoplanets}
\begin{equation}
 K=a_b\sin i_3=\left(\frac{P_3}{2\pi}\right)^{2/3}
 \frac{m_3\sin i_3}{(m_1+m_2+m_3)^{2/3}},
 \label{eq:delay_amplitude}
\end{equation}
where $a_b$ is the semimajor axis of the DWD's orbit about the triple barycenter, $P_3$ is the outer period and $i_3$ is the angle between the outer orbital angular momentum and the line of sight.
At fixed inclination, a more massive companion or a longer outer period produces a larger $K$.
Along a contour of fixed $K$ in Fig.~\ref{fig:delay_mass}, the companion mass decreases as the outer period increases.
At fixed $P_3$ and $K$, an edge-on orbit gives the minimum companion mass.
For the adopted inner binary mass of $0.82\,M_\odot$ in J1539, the injection with $P_3=2\,\mathrm{yr}$ and $K=10\,\mathrm{s}$ corresponds to a minimum companion mass of $11.7\,M_{\mathrm J}$.
The symbols $M_\odot$ and $M_{\mathrm J}$ denote the solar and Jupiter masses, respectively.

The arrival time $t$ is measured at the Solar system barycenter with the constant propagation time subtracted.
The outer orbit changes the line-of-sight displacement of the DWD barycenter relative to the triple barycenter.
In geometric units, this displacement gives the propagation delay $\tau_3(t_{\rm e})$ that relates the arrival time $t$ to the emission time $t_{\rm e}$ by~\citep{Borkovits2016KeplerTriples}
\begin{equation}
 t-t_{\rm e}=\tau_3(t_{\rm e})=K\sin\!\left[\frac{2\pi(t_{\rm e}-t_3)}{P_3}+\phi_3\right],
 \label{eq:retarded_time}
\end{equation}
where $\phi_3$ is the outer orbital phase at the reference epoch $t_3$ and a positive delay corresponds to a later arrival.
We solve Eq.~\eqref{eq:retarded_time} for the emission time at each arrival time.
The midpoint of the simulated GW observations defines $t=0$ and corresponds to barycentric modified Julian date 65058.5 on the barycentric dynamical time scale.
We sample the outer phase at $t=0$ and transform it to the reporting epoch $t_3$, corresponding to 57000 on the same scale.

The propagation delay in Eq.~\eqref{eq:retarded_time} shifts the arrival time of each eclipse.
The residual relative to the reference ephemeris for the $j$th eclipse is
\begin{equation}
 (O-C)_j=\tau_3(t_{{\rm e},j})+\delta t_j+\epsilon_j,
 \label{eq:eclipse_residual}
\end{equation}
where $t_{{\rm e},j}$ is the mid-eclipse emission time, $\delta t_j$ contains the local ephemeris correction and observing-group offset, and $\epsilon_j$ is the measurement error.
Over a short arc of the outer orbit, shifts in the reference epoch and inner period can absorb the constant and linear parts of the delay.
A fitted period drift can also absorb part of its curvature.
Eclipse timings therefore constrain $K$ through the variations that remain at the observed epochs after the ephemeris fit~\citep{Bours2016EclipseTiming}.

The same outer motion also changes the measured RV~\citep{Danielski2019CircumbinaryCompanions}.
Differentiating the propagation delay in Eq.~\eqref{eq:retarded_time}
with respect to the emission time gives the line-of-sight reflex velocity of the inner binary
\begin{equation}
 v_3(t_{\rm e})=
 \frac{\mathrm{d}\tau_3(t_{\rm e})}{\mathrm{d}t_{\rm e}}=
 \frac{2\pi K}{P_3}\cos\!\left[\frac{2\pi(t_{\rm e}-t_3)}{P_3}+\phi_3\right].
 \label{eq:outer_reflex}
\end{equation}
The reflex velocity changes the apparent systemic velocity over the outer orbit.
The same delay also shifts the inner orbital phase $\varphi_{\rm in}$ sampled during each exposure.
Taking positive velocities to indicate recession, we write the mean RV over the $j$th exposure as
\begin{equation}
 \bar v_j=\gamma_{g(j)}+
 \left\langle v_3(t_{\rm e})+K_{\rm RV}\sin\varphi_{\rm in}(t_{\rm e})\right\rangle_j,
 \label{eq:exposure_rv}
\end{equation}
where $g(j)$ identifies the observing group of the $j$th RV measurement.
The baseline $\gamma_{g(j)}$ is the sum of the systemic velocity and the velocity zero-point offset of that group.
The operator $\langle\cdot\rangle_j$ averages over the arrival-time interval of the exposure.
Each measured RV is compared with its own exposure-averaged prediction $\bar v_j$.
For the white dwarf of mass $m_a$ whose velocity is measured, the inner-orbit RV semi-amplitude is $K_{\rm RV}=(2\pi/P_{\rm in})^{1/3}m_b\sin\iota/(m_a+m_b)^{2/3}$, where $m_b$ is the mass of its companion.
The inner orbital period and inclination are denoted by $P_{\rm in}$ and $\iota$, respectively.
The delay shifts the eclipse times and the phase of the inner RV curve, while its time derivative contributes to the measured RV.

\subsection[Gravitational-Wave Signal and Detector Response]{Gravitational-Wave Signal and Detector Response}

The same propagation delay modulates the GW phase~\citep{Seto2008CircumbinaryPlanets,Wu2026GlobularClusters}.
At $t=0$, $f_0$ and $\dot f_0$ denote the intrinsic GW frequency and its first derivative, and $\phi_0$ denotes the initial GW phase.
For an intrinsic GW frequency that evolves linearly with time, the isolated binary has a complex waveform $h_0(t)$ with strain amplitude $\mathcal A$~\citep{Cornish2007BayesianModelSelection}.
Evaluating its phase at the emission time $t_{\rm e}$ gives the waveform $h_3(t)$ in the presence of a third body,
\begin{equation}
 \begin{aligned}
 h_0(t)&=\mathcal A\,\mathrm e^{\mathrm i(\phi_0+2\pi f_0t+\pi\dot f_0t^2)},\\
 h_3(t)&=\mathcal A\,\mathrm e^{\mathrm i(\phi_0+2\pi f_0t_{\rm e}+\pi\dot f_0t_{\rm e}^2)}
       =h_0(t)\,\mathrm e^{\mathrm i\Delta\Phi(t)},
 \end{aligned}
 \label{eq:source_waveforms}
\end{equation}
with the third-body phase shift
\begin{equation}
 \Delta\Phi(t)=-2\pi(f_0+\dot f_0t)\,\tau_3(t_{\rm e})
 +\pi\dot f_0\,\tau_3^2(t_{\rm e}).
 \label{eq:outer_phase_shift}
\end{equation}
We compute the full phase shift using the emission time $t_{\rm e}$ obtained from Eq.~\eqref{eq:retarded_time}.
At fixed delay and frequency derivative, a higher GW frequency yields a larger phase shift in magnitude~\citep{McGrath2026GravitationalWaveRadialVelocity}.
We fit $\dot f_0$ independently of the masses to allow for intrinsic orbital evolution, including a possible contribution from tides~\citep{Piro2011WhiteDwarfTides}.
This freedom also allows an isolated-binary template to absorb part of a slowly varying outer-orbit modulation.

At the GW reference epoch, the dominant harmonic of a circular binary has frequency $f_0=2/P_{\rm in}$, where $P_{\rm in}$ is the inner orbital period at that epoch.
Its strain amplitude depends on the chirp mass $\mathcal M_c$ and luminosity distance $D_L$ through~\citep{Korol2022ObservationalDWDPopulation}
\begin{equation}
 \mathcal A=\frac{2\mathcal M_c^{5/3}(\pi f_0)^{2/3}}{D_L},
 \qquad
 \mathcal M_c=\frac{(m_1m_2)^{3/5}}{(m_1+m_2)^{1/5}}.
 \label{eq:strain_amplitude}
\end{equation}
With this definition of $\mathcal A$, the plus and cross polarizations carry the inclination factors $1+\cos^2\iota$ and $2\cos\iota$, respectively.
We project these polarizations onto each optical link.
At fixed orbital period, the GW amplitude constrains $\mathcal M_c^{5/3}/D_L$, while the inner RV semi-amplitude constrains $m_b\sin\iota/(m_a+m_b)^{2/3}$.
These complementary measurements can tighten constraints on the inner binary even when the outer modulation is weak.

The EM orbital period sets the fixed reference GW frequency $f_{\rm ref}$ for each simulated data set.
In each uninterrupted observing segment, the carrier frequency $f_c$ is the Fourier frequency closest to $f_{\rm ref}$.
We sample the source frequency $f_0$ around $f_{\rm ref}$.
The slow evolution of the intrinsic GW frequency allows us to write the perturbed waveform as the product of a carrier and a slowly varying complex envelope, $h_3(t)=h_{\rm slow}(t)\,\mathrm e^{2\pi\mathrm i f_ct}$~\citep{Cornish2007BayesianModelSelection}.
The complex envelope is $h_{\rm slow}(t)=h_0(t)\,\mathrm e^{\mathrm i[\Delta\Phi(t)-2\pi f_ct]}$.
The Fourier transform at frequency $f$ is computed over the current observing segment as
\begin{equation}
 \begin{aligned}
 \widetilde h_3(f)
  &=\int h_3(t)\,\mathrm e^{-2\pi\mathrm i ft}\,\mathrm{d}t
   =\int h_{\rm slow}(t)\,\mathrm e^{-2\pi\mathrm i(f-f_c)t}\,\mathrm{d}t\\
  &=\widetilde h_{\rm slow}(f-f_c),
 \end{aligned}
 \label{eq:slow_envelope}
\end{equation}
where $\widetilde h_{\rm slow}$ is the envelope spectrum.
Removing the carrier leaves a narrow band centered near zero frequency, so the envelope can be sampled on a coarser time grid.
It retains both the intrinsic frequency drift and the full third-body phase modulation.

The response of each optical link uses the GW waveform at the laser emission and reception events.
We evaluate the third-body delay at the corresponding GW time for each event.
A fast Fourier transform of each link envelope gives coefficients at offsets $f-f_c$, which we map to the physical frequencies $f$.
Using the rigid, equal-arm response, we combine the positive-frequency coefficients of the real link responses into the $A,E,T$ channels of second-generation time-delay interferometry~\citep{Li2025GWSpace}.
In a single-threaded narrow-band benchmark, generating the four-year LISA responses with the slow-envelope method took about 0.5\% of the time required for direct time-domain sampling at approximately $5f_0$.

For each detector, we adopt the one-sided instrumental noise power spectral densities (PSDs) of the $A,E,T$ channels~\citep{Li2025GWSpace}.
The total noise PSDs are the sum of the instrumental and foreground PSDs.
For LISA, Taiji, and TianQin, we adopt the four-year Galactic confusion foreground fits of \citet{Wu2023GalacticConfusionForeground} and use the channel responses to convert the equivalent strain PSDs to $A,E,T$ spectra~\citep{Wu2026TDIPolarizations}.
The numerical likelihood retains the full noise covariance among the $A,E,T$ channels of each detector.
For the network, we neglect correlations between detectors arising from the shared Galactic foreground.
For Galactic binaries above about 2~mHz, including all three eclipsing binaries in our sample, these correlations have little effect on the network SNR and parameter uncertainties~\citep{Du2026CorrelatedGalacticForeground}.
Within each detector, the cross spectra are negligible at the frequencies used here, so the noise-weighted inner product takes the diagonal form~\citep{Katz2022BayesianCompanionCharacterisation}
\begin{equation}
 (a\mid b)=4\,\mathrm{Re}\sum_{d,c}\int_0^\infty
 \frac{\tilde a_{dc}^{*}(f)\,\tilde b_{dc}(f)}{S_{dc}(f)}\,\mathrm{d}f ,
 \label{eq:noise_product}
\end{equation}
where $d$ indexes the detectors and $c$ indexes the $A,E,T$ channels.
The quantities $\tilde a_{dc}$ and $\tilde b_{dc}$ are the Fourier coefficients of the two signals in the corresponding channel, and $S_{dc}(f)$ is its one-sided total noise PSD.
The single-detector analysis uses LISA, and the network analysis uses LISA, Taiji, and TianQin.
Table~\ref{tab:targets} lists the four-year optimal LISA SNR, computed as $\rho_{\rm GW}=\sqrt{(h_0\mid h_0)}$.

\subsection{Bayesian Inference}

For each DWD, we compare the isolated-binary hypothesis $H_0$ with the companion hypothesis $H_1$, in which a dark body orbits the inner binary.
The sampled source parameters for the joint EM and GW analyses are
\begin{equation}
 \theta_0 = (m_a,m_b,D_L,|\cos\iota|,f_0,\dot f_0,\psi),\; \theta_1 = (\theta_0,P_3,K,\phi_3),
 \label{eq:source_parameters}
\end{equation}
where $\psi$ is the GW polarization angle.
We report the inclination as $\arccos|\cos\iota|$, so $\iota$ and $\pi-\iota$ map to the same reported angle.
The masses $m_a$ and $m_b$ retain their observational identities during the fit.
The masses are ordered as $m_1\geq m_2$ when reporting results.
The chirp mass $\mathcal M_c$ and strain amplitude $\mathcal A$ are derived from the source parameters. The sky position is fixed by EM astrometry.
The EM-only analysis omits $f_0$, $\dot f_0$, and $\psi$. Under $H_0$, $K$ is set to zero.
The single-detector and network analyses use the same source parameterization.

The priors are uniform in the GW-specific and outer-orbit variables listed in Table~\ref{tab:priors}.
We sample the component masses, luminosity distance, and inclination, incorporating the source-specific EM constraints described in Sec.~\ref{sec:observations} where available.
For sources without a separate EM constraint on inclination, we adopt a prior uniform in $|\cos\iota|$.
In the GW likelihood we integrate over a common initial phase $\phi_0$ with a uniform prior over one cycle and average with equal weights over the two signs of $\cos\iota$.

\begin{table}[ht!]
 \caption{Prior Ranges for Selected Sampled Parameters}
 \label{tab:priors}
 \centering
 \renewcommand{\arraystretch}{1.2}
 \begin{tabular*}{\columnwidth}{@{}p{0.45\columnwidth}@{\extracolsep{\fill}}p{0.51\columnwidth}@{}}
  \hline
  Parameter & Uniform Range \\
  \hline
  $|\cos\iota|$ & $[0,1]$ \\
  $f_0$ [Hz] & $[0.99,1.01]f_{\rm ref}$ \\
  $\dot f_0$ [$10^{-15}\,\mathrm{Hz\,s^{-1}}$] & $[-2,2]$ \\
  $\psi$ [rad] & $[0,\pi/2]$ \\
  $\log_{10}[P_3/\mathrm{yr}]$ & $[\log_{10}0.3,\log_{10}30]$ \\
  $\log_{10}[1+K/\mathrm{s}]$ & $[0,4]$ \\
  $\phi_3$ [rad] & $[0,2\pi]$ \\
  \hline
 \end{tabular*}
\end{table}

At fixed nuisance parameters, we evaluate the eclipse-timing or RV data with a Gaussian log likelihood~\citep{Hara2025FENRIR}
\begin{equation}
 \ln\mathcal L_{\rm EM}=-\frac12\left[\boldsymbol r^{\mathsf T}\Sigma^{-1}\boldsymbol r+\ln\det(2\pi\Sigma)\right].
\end{equation}
The residual vector $\boldsymbol r$ contains the observed $O-C$ values minus the predictions in Eq.~\eqref{eq:eclipse_residual} for eclipse timings, or the measured velocities minus the exposure-averaged predictions in Eq.~\eqref{eq:exposure_rv} for RVs.
The covariance matrix $\Sigma$ includes the measurement uncertainties and, where applicable, shared errors and excess scatter.
For the eclipse timings, we marginalize over the local ephemeris, observing-group offsets, and excess scatter.
The RV fit varies the historical inner orbital period, orbital phase, and excess scatter, while marginalizing over the systemic velocity and group offsets.

We use the recorded exposure times for J2322 and allow separate unknown durations for two exposure groups in J0935 and three in J1239.
For the companion model of J0935 fitted to the archival data, we integrate over the historical RV phase and recover it from its conditional posterior.
For J1239, the relative light curve and RVs are fitted with a common inner orbital period at the EM epochs.
The photometric baseline and the coefficients of the first two orbital harmonics are marginalized over.
We include each EM constraint once.
When a published analysis reports marginal constraints on several parameters without their joint covariance, we use a diagonal approximation.
For J0651 and J0538, we also treat the eclipse shape and timing constraints as approximately independent.
The EM and GW models share the same outer orbit, while the GW initial phase is marginalized over independently of the archival inner-orbit phase.

For each binary we simulate one GW data set with a companion at $P_3=2$~yr and $K=10$~s and another with $K=0$.
Both scenarios use the same archival EM measurements, with one GW noise realization per scenario.
For each source, we select an outer phase at the reference epoch $\mathrm{BMJD(TDB)}=57\,000$.
The two EM fits use the same inner-binary parameters, with the timing or RV nuisance parameters refitted or marginalized over as appropriate.
When screening injections against the archival eclipse timings or RVs, we allow a decrease of up to 3 in log likelihood relative to the isolated-binary fit.
For an edge-on dark companion, we use the predicted \textit{Gaia} scan times and directions to refit the five astrometric parameters at four longitudes of the ascending node.
We treat the orbital contribution as negligible if both the rms along-scan residual and the absolute parallax shift are at most one tenth of the catalog parallax uncertainty at all four orientations.
For J0935, blending with the neighboring M dwarf prevents us from assessing astrometric compatibility with this check.

For simulated GW data $d$ and a channel template $h$ for either hypothesis at fixed phase and orientation, the Gaussian log likelihood is~\citep{Cutler1994InspiralParameterEstimation}
\begin{equation}
 \ln\mathcal L_{\rm GW}=-\frac{1}{2}(d-h\mid d-h)+\mathrm{const},
 \label{eq:gw_likelihood}
\end{equation}
where the additive constant is the same for both models evaluated on the same data.
The EM and GW measurement errors are conditionally independent, giving the joint likelihood $\mathcal L_{\rm EM+GW}=\mathcal L_{\rm EM}\mathcal L_{\rm GW}$.
For a given data set $D$, the model evidence and log Bayes factor are~\citep{Katz2022BayesianCompanionCharacterisation}
\begin{equation}
 \begin{aligned}
 Z_j(D)&=\int \mathcal L(D\mid\theta_j,H_j)\,\pi(\theta_j\mid H_j)\,\mathrm d\theta_j,\\
 \ln B_{10}&=\ln Z_1(D)-\ln Z_0(D),
 \end{aligned}
 \label{eq:model_evidence}
\end{equation}
where $H_j$ denotes either $H_0$ or $H_1$, and $\pi(\theta_j\mid H_j)$ is the corresponding normalized prior on the source parameters.
In this expression, the likelihood is marginalized over the EM nuisance parameters whenever archival data are included.
The two evidences are evaluated for the same data set, and $\ln B_{10}>0$ favors the companion model.
For comparison, the detection threshold adopted by \citet{Katz2022BayesianCompanionCharacterisation} corresponds to $\ln B_{10}=2.5$ in our convention.

We sample the parameter posteriors with two independent ensembles using \textsc{emcee}~\citep{ForemanMackey2013Emcee}.
Convergence checks use the ratios of chain length to integrated autocorrelation time and compare posterior locations and widths between the two ensembles.
For multimodal solutions we also check the relative weights of the period aliases.
We evaluate the model evidences by importance sampling and check them against independent estimates.
Across the 24 joint EM and GW comparisons, the Monte Carlo standard errors on $\ln B_{10}$ range from 0.023 to 0.067.

To explore outer orbits beyond the common injection, we vary $P_3$ and $K$ while holding each source's outer phase fixed at the midpoint of the GW observations.
Waveform residuals have been used to assess the signatures of circumbinary planets and repeated GW lensing~\citep{McGrath2026MultimessengerExoplanets,Wu2026RepeatedLensing}.
At each grid point, we fit an isolated-binary template to the companion waveform $h_3$~\citep{Katz2022BayesianCompanionCharacterisation}.
The residual SNR measures the modulation that remains after this fit, with the noise weighting of Eq.~\eqref{eq:noise_product},
\begin{equation}
 \rho_{\rm res}^2=\min_{\theta_0}\bigl(h_3(\theta_1)-h_0(\theta_0)\mid h_3(\theta_1)-h_0(\theta_0)\bigr).
 \label{eq:residual_snr}
\end{equation}
At fixed injected $\theta_1$, we minimize the residual over $\theta_0$, profiling over the template's initial phase.
Both waveforms include the detector response.
The network fit uses one set of binary parameters across all three detectors.
For this waveform comparison, the best-fit GW log-likelihood difference is $\rho_{\rm res}^2/2=4.5$ at our reference value of $\rho_{\rm res}=3$~\citep{Cutler1994InspiralParameterEstimation}.
We use the Bayes factor in Eq.~\eqref{eq:model_evidence} to compare the two hypotheses for the representative injections and the residual SNR to map waveform sensitivity across outer periods and delays.

\section{Results}
\label{sec:results}

\subsection{Electromagnetic Constraints}
\label{sec:em_constraints}

\begin{figure}[ht!]
 \centering
 \includegraphics[width=\columnwidth]{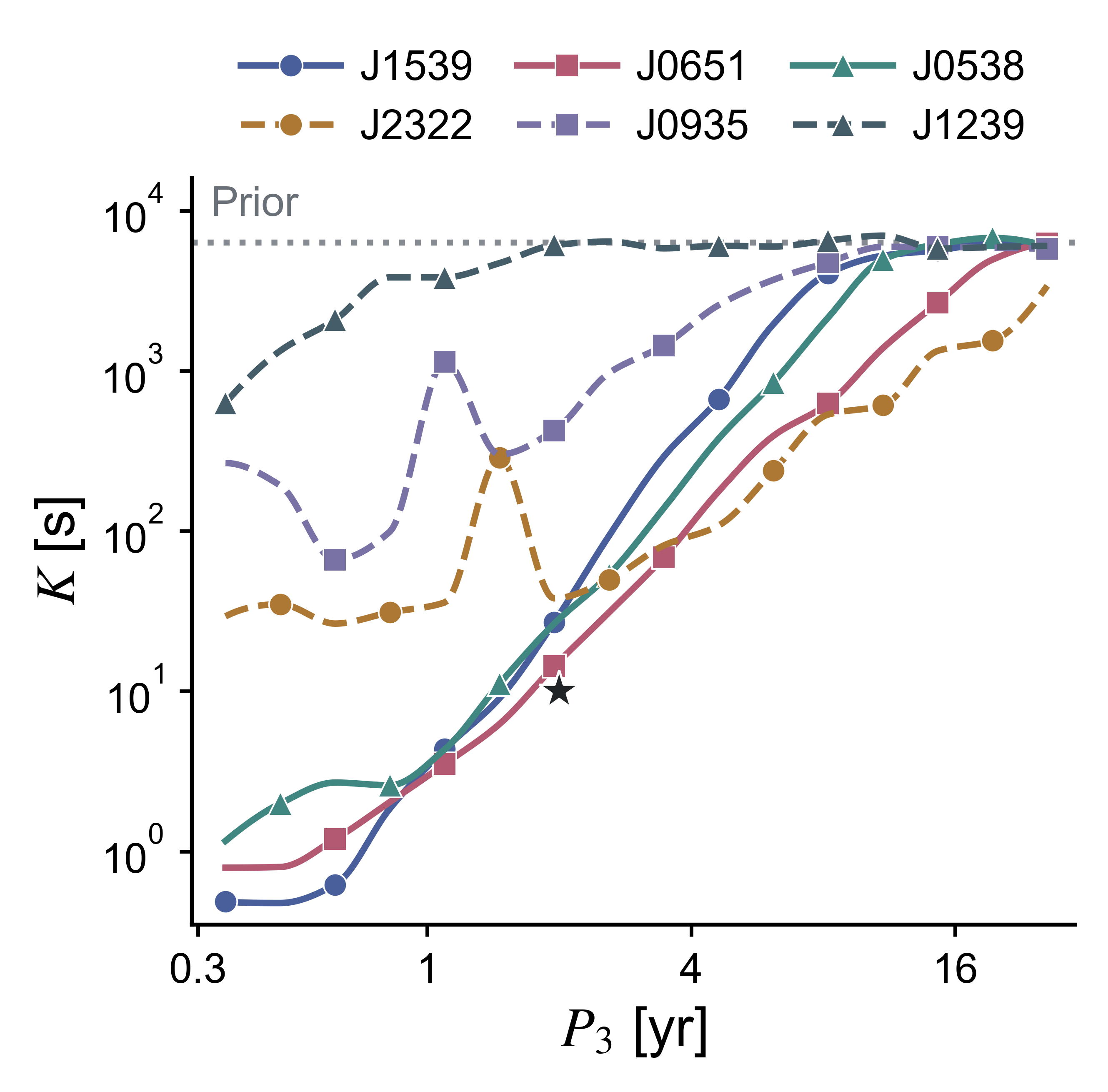}
 \caption{Upper limits on the delay semi-amplitude from the archival EM data. The curves give the 95th percentile of the delay semi-amplitude in each outer-period bin, with solid lines for eclipse timings and dashed lines for RVs. The dotted gray line marks the 95th percentile of the prior for $K$. The black star marks the common GW injection at $P_3=2$~yr and $K=10$~s.}
 \label{fig:em_limits}
\end{figure}

We first use the archival EM measurements to constrain possible outer orbits, then assess which companions could be identified with four years of simulated GW observations.
Under the companion hypothesis, the curves in Fig.~\ref{fig:em_limits} give the 95\% upper credible limit $K_{95}$ on the delay semi-amplitude $K$ in each outer-period bin.
After marginalizing over the outer phase and the other fitted parameters, 5\% of the posterior probability in each period bin lies at $K>K_{95}$.
In the bin containing the injected outer period of two years, the eclipse timings give $K_{95}$ values of 27, 14, and 26~s for J1539, J0651, and J0538, respectively.
The RV measurements give corresponding values of 38, 424, and 6095~s for J2322, J0935, and J1239, respectively.
For J1539, a delay of 27~s corresponds to a minimum companion mass of about $32\,M_{\mathrm J}$ for a two-year, edge-on outer orbit, using the binary mass adopted in Fig.~\ref{fig:delay_mass}.

The upper limits generally rise toward longer outer periods.
For J1539, the eclipse timing limit rises from 27~s near two years to about 4100~s near eight years.
When the observations cover only a short arc of the outer orbit, the fitted ephemeris can absorb the constant and linear parts of the delay over that arc.
For the RV measurements, a longer outer period also reduces the reflex velocity semi-amplitude, which scales as $P_3^{-1}$ at fixed $K$ in Eq.~\eqref{eq:outer_reflex}.
At $P_3=2$~yr and $K=10$~s, the semi-amplitude is only $0.30\,\mathrm{km\,s^{-1}}$.

The source with the tightest upper limit changes with outer period.
In the bin containing eight years, the RV limit for J2322 is about 530~s, below even the tightest eclipse timing limit of about 620~s.
The RV observations span nearly a full cycle of a two-year outer orbit for J2322 but only about 1\% of a cycle for J1239, as shown in \mbox{Fig.~\ref{fig:observations} (c)}.
For J1239, the upper limit of 6095~s in this period bin is close to the 95th percentile of the prior, 6310~s.
The short RV baseline therefore provides little additional constraint on $K$ at this period.
The RV limits also show local peaks near 1.1~yr for J0935 and 1.5~yr for J2322.
In both peak bins, a small group of samples in the high-delay tail of the posterior occupies a narrow range of outer phases.
For J2322, this tail raises $K_{95}$ from 36 to 286~s across adjacent bins, while the median changes only from 4.8 to 5.1~s.

The companion injection at $P_3=2$~yr and $K=10$~s lies below all six upper limits in Fig.~\ref{fig:em_limits}.
At the selected phases, the differences in EM log likelihood between the six companion injections and the corresponding isolated binaries range from $-0.453$ to $+0.297$.
All six injections therefore pass the timing or RV check.

\subsection{Third-Body Detectability}

\begin{figure}[ht!]
 \centering
 \includegraphics[width=\columnwidth]{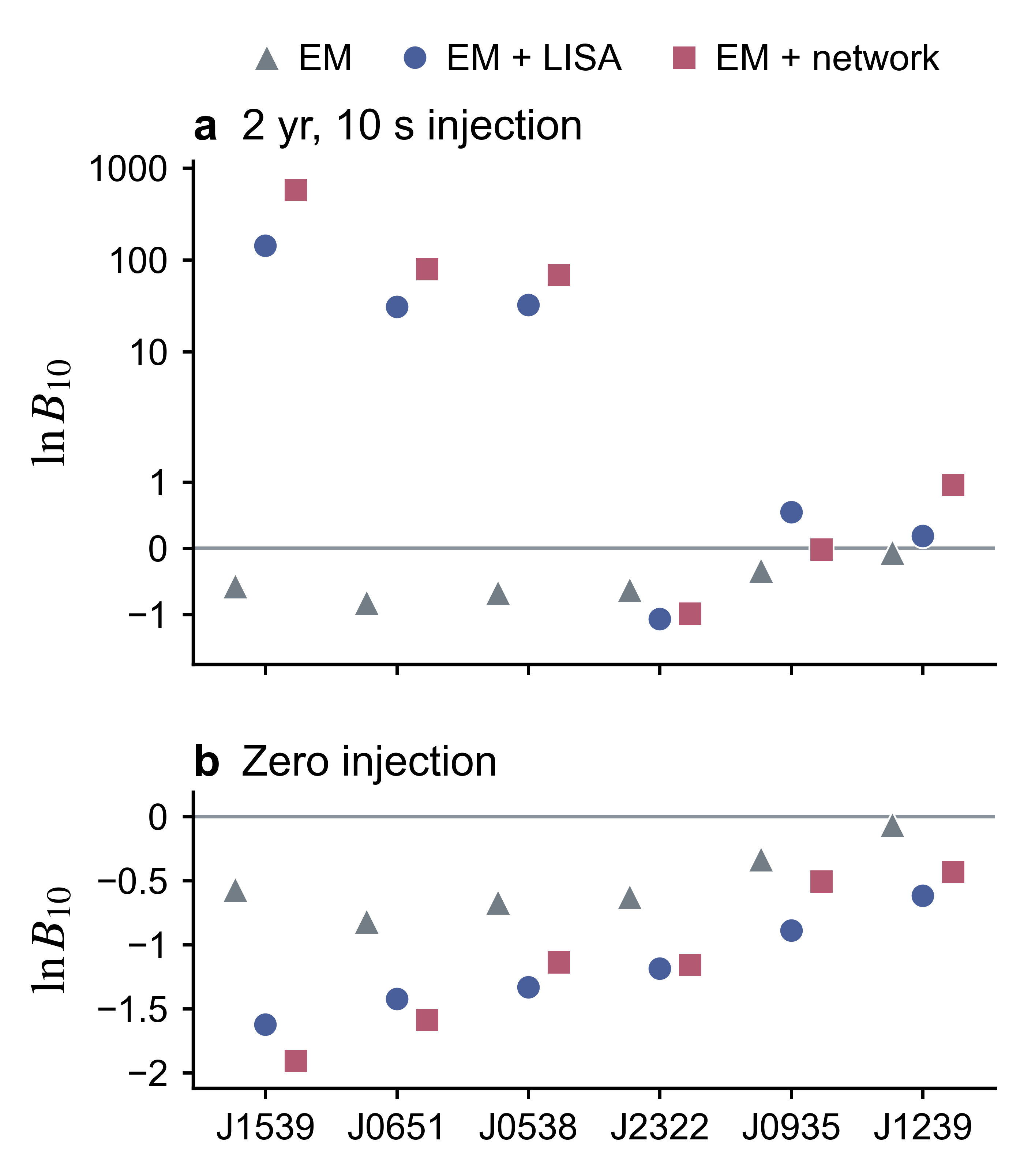}
 \caption{Log Bayes factors $\ln B_{10}$ for a third body. (a) shows the companion injection with $P_3=2$~yr and $K=10$~s. (b) shows the zero-delay injection on a linear vertical scale. In (a), the vertical scale is linear for $\lvert\ln B_{10}\rvert\leq 2$ and logarithmic outside this range. Gray triangles repeat the same archival EM result in both panels. Blue circles and red squares show the results after adding LISA and the three-detector network, respectively. The horizontal line marks equal evidence for the two hypotheses. We use $\ln B_{10}\geq 2.5$ as the reference detection threshold.}
 \label{fig:companion_evidence}
\end{figure}

\begin{figure}[ht!]
 \centering
 \includegraphics[width=\columnwidth]{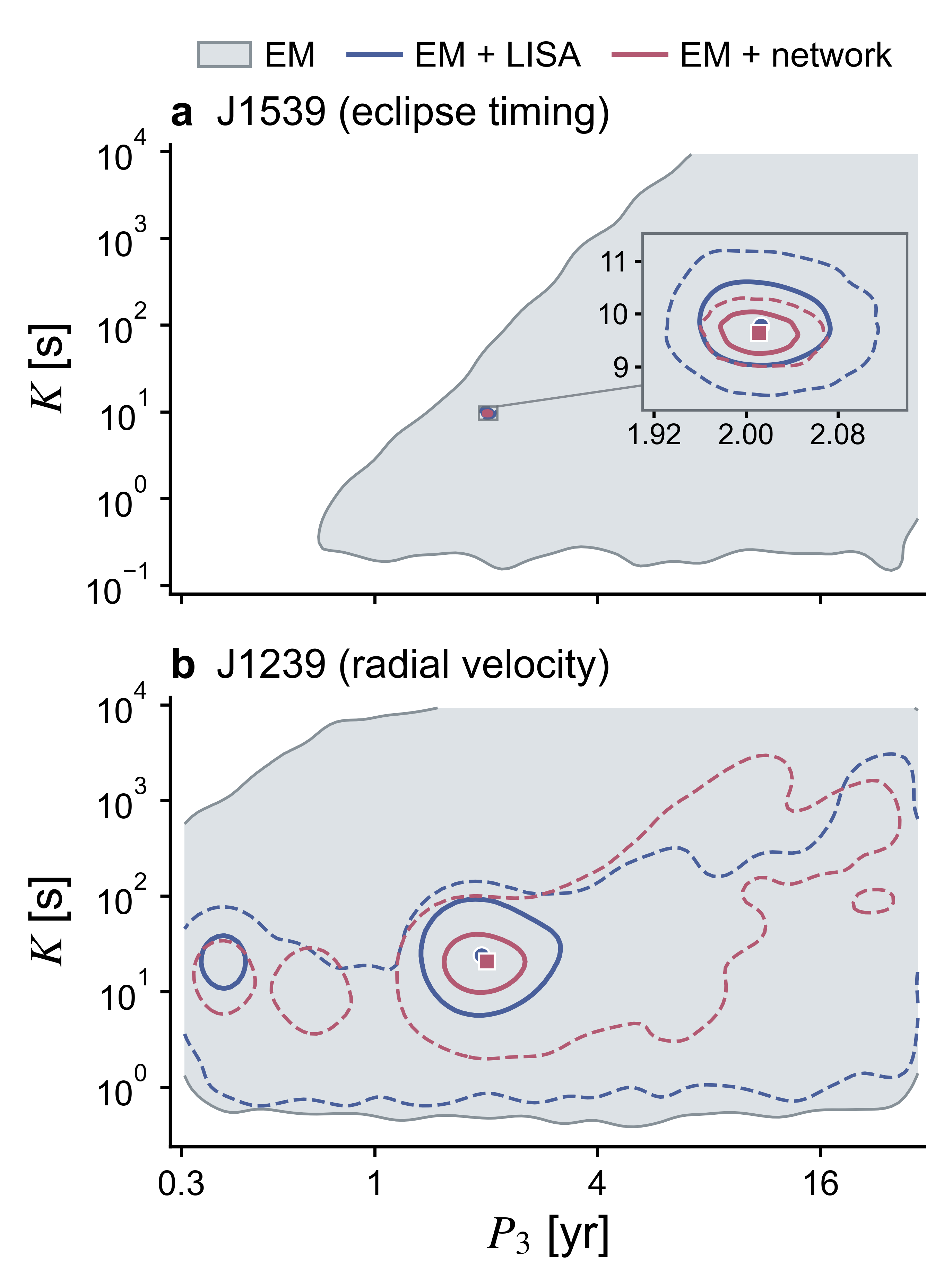}
 \caption{Outer-period and delay posteriors under $H_1$ for the injection with $P_3=2$~yr and $K=10$~s. (a) shows J1539, with an inset around the injected period. (b) shows J1239. Gray shading encloses 95\% of the joint EM posterior. Blue and red contours show the results after adding LISA and the network, respectively, with solid and dashed lines enclosing 68\% and 95\% of the joint posterior.}
 \label{fig:outer_recovery}
\end{figure}

\begin{figure}[ht!]
 \centering
 \includegraphics[width=\columnwidth]{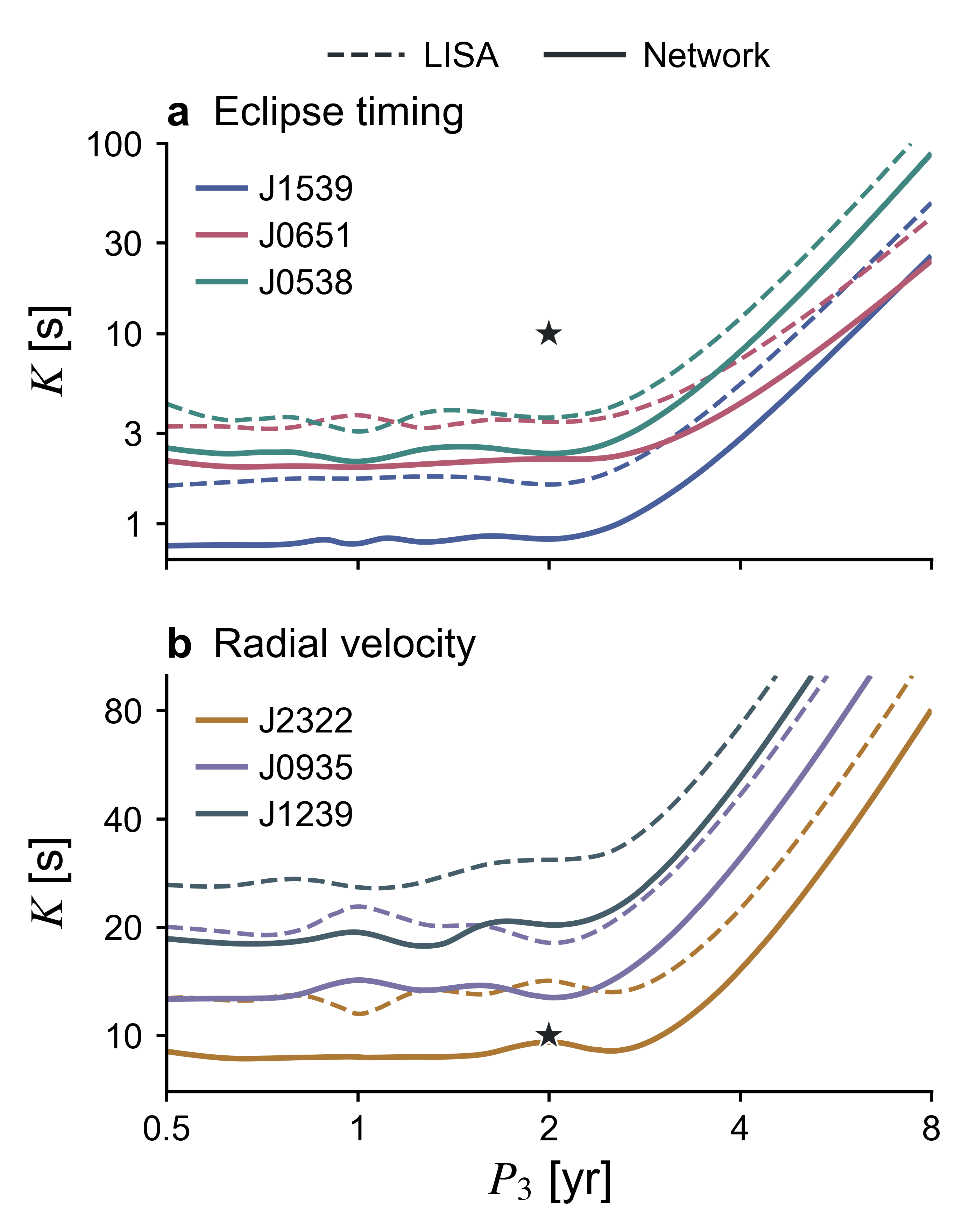}
 \caption{Delay semi-amplitude required to reach $\rho_{\rm res}=3$. (a) shows the eclipse-timing targets. (b) shows the RV targets. Each color denotes one source, with dashed curves for LISA and solid curves for the network. For each source, we hold the outer phase fixed at the midpoint of the GW observation and interpolate the residual SNRs over outer period and delay. The curves show GW sensitivity across the scanned range, including points that fail the archival EM check. The black star marks the common injection at $P_3=2$~yr and $K=10$~s.}
 \label{fig:companion_sensitivity}
\end{figure}

We use four years of simulated GW observations to test whether companion scenarios consistent with the archival EM data in Sec.~\ref{sec:em_constraints} can be distinguished from isolated binaries.
Figure~\ref{fig:companion_evidence} compares the log Bayes factors from the archival EM data alone with those obtained after adding simulated GW observations.
Both panels use the same EM measurements.
We inject the companion only into the simulated GW signal and use one GW noise realization per source and scenario.
Within each scenario, the LISA and network analyses use the same LISA data for each source.
The EM data alone give $\ln B_{10}$ between $-0.82$ and $-0.06$ across the six binaries, slightly favoring the isolated-binary model in every case.
Long-term monitoring of three other eclipsing DWDs also found no significant eclipse timing variations~\citep{Yates2026EclipseTimeVariations}.

For the companion injection in Fig.~\ref{fig:companion_evidence} (a), EM + LISA strongly favors the companion model for all three eclipse-timing targets, with $\ln B_{10}$ of approximately 143, 31, and 32 for J1539, J0651, and J0538, respectively.
Adding Taiji and TianQin raises these values to 578, 80, and 68.
For J1539, the residual SNR increases from 18.50 for LISA to 35.87 for the network.
Since the best-fit GW log-likelihood difference in the waveform comparison scales with $\rho_{\rm res}^2$, the nearly twofold increase in residual SNR helps explain the roughly fourfold increase in $\ln B_{10}$.

For the three RV targets, $\ln B_{10}$ ranges from $-1.06$ to $0.95$ across the two detector configurations, below the reference threshold of 2.5 in every case.
For J0935, some companion orbits still fit the network data better than an isolated binary.
Averaged over the parameter values allowed by EM + LISA, however, the isolated-binary model predicts the additional Taiji and TianQin data slightly better in this realization.
The log Bayes factor therefore falls from $0.55$ to $-0.014$, leaving the two models with nearly equal support.
For the zero-delay injections in Fig.~\ref{fig:companion_evidence} (b), adding GW data lowers all 12 log Bayes factors relative to EM alone.
The resulting values range from $-1.91$ to $-0.43$, favoring the isolated-binary model in every case.

The higher GW frequencies of the eclipse-timing targets help explain the contrast in Fig.~\ref{fig:companion_evidence} (a).
Their frequencies range from 2.31 to 4.82~mHz, compared with 1.48 to 1.67~mHz for the RV targets, as listed in Table~\ref{tab:targets}.
For the same propagation delay, the phase shift in Eq.~\eqref{eq:outer_phase_shift} is larger at higher GW frequencies.
On the LISA sensitivity curve, the noise is lower at the frequencies of the eclipse-timing targets.
Their four-year LISA SNRs range from 80.4 to 86.7, compared with 17.7 to 32.5 for the RV targets.
Despite being the most distant binary in the sample, with a spectrophotometric distance of $2.34\pm0.14$~kpc~\citep{Burdge2019OrbitalDecay}, J1539 has the highest LISA SNR.
The larger phase shifts and higher GW SNRs help explain why the companion model is more strongly favored for the eclipse-timing targets in this injection test.

To assess outer-orbit recovery under $H_1$, we compare the posteriors for the eclipse-timing target J1539 and the RV target J1239 in Fig.~\ref{fig:outer_recovery}.
For J1539, adding LISA to the eclipse timings reduces the widths of the central 95\% credible intervals for both $P_3$ and $K$ by more than 99\%, as shown in Fig.~\ref{fig:outer_recovery} (a).
Both joint posteriors concentrate near the injected orbit.
The network gives median values of 2.011~yr for the period and 9.64~s for the delay semi-amplitude.
With EM + network, the central 95\% credible intervals for $P_3$ and $K$ are 41\% and 51\% narrower, respectively, than with EM + LISA.
In Fig.~\ref{fig:outer_recovery} (b), J1239 retains a separate short-period mode and an extended tail toward longer periods and larger delays.
The network period posterior peaks near the injected value and has a median of 2.01~yr, but its central 95\% interval extends from 1.43 to 14.62~yr.
The median delay is 20.7~s, with a central 95\% interval of 3.4--414~s, wider than with EM + LISA.
For J1239, the joint 95\% credible region covers about 70\% less area on the logarithmic axes with EM + network than with EM alone.
It remains much broader than the corresponding region for J1539.
Under $H_1$, the injected period is consistent with the J1239 data alongside a wide range of longer periods.
The model comparison gives only $\ln B_{10}=0.95$ for EM + network.

To extend the comparison beyond the common injection, we scan outer periods from 0.5 to 8~yr at the selected outer phase for each source.
Figure~\ref{fig:companion_sensitivity} shows the delay semi-amplitude $K$ corresponding to $\rho_{\rm res}=3$.
At the selected outer phase, delays above each curve give a residual SNR greater than 3 within the scanned range.
At $P_3=2$~yr, the network reaches the reference residual SNR at delays of about 0.8--2.3~s for the eclipse-timing targets and 9.6--20~s for the RV targets, as shown in Fig.~\ref{fig:companion_sensitivity} (a) and (b), respectively.
The required delay is lower with the network than with LISA alone for all six sources at this period.

For J1539, the EM upper limit is $K_{95}=27$~s in the period bin containing two years, and the network residual SNR reaches 3 at $K=0.83$~s for the selected phase.
At the injection of $K=10$~s, which is consistent with the 98 eclipse times used in the fit, the joint analyses strongly favor the companion model for both detector configurations, as shown in Fig.~\ref{fig:companion_evidence} (a).
A separate check using two JWST eclipse times from 2023 provides little discrimination between the models once we marginalize over the uncertain cycle count.
Adopting the cycle count from the published long-baseline ephemeris favors the isolated-binary prediction~\citep{Shaw2025JWSTClock}.

Beyond about two years, the delay required to reach the reference residual SNR generally increases with outer period, as shown in Fig.~\ref{fig:companion_sensitivity}.
At a fixed delay of 10~s, the network residual SNR for J1539 falls from 35.87 to 10.72 and 1.17 as the outer period increases from two to four and eight years.
The four-year observing window spans two cycles, one cycle, and half a cycle of these orbits, respectively.
For the eight-year orbit at the selected phase, refitting the inner binary's GW frequency and its derivative absorbs much of the smooth phase drift over the observed half-cycle, leaving a smaller residual.

J2322 illustrates the difference between crossing the residual SNR reference line and identifying a companion in the data.
At the common injection, adding Taiji and TianQin raises the residual SNR from 2.12 to 3.13, just above the reference level of 3.
Yet the archival EM data combined with the noisy GW data give $\ln B_{10}$ close to $-1$ for both detector configurations.
Even for RV targets with weak evidence for a companion, the GW signal from the inner orbit can still improve measurements of the binary itself.

\subsection[Constraints on the Inner Binary]{Constraints on the Inner Binary}

\begin{figure}[ht!]
 \centering
 \includegraphics[width=\columnwidth]{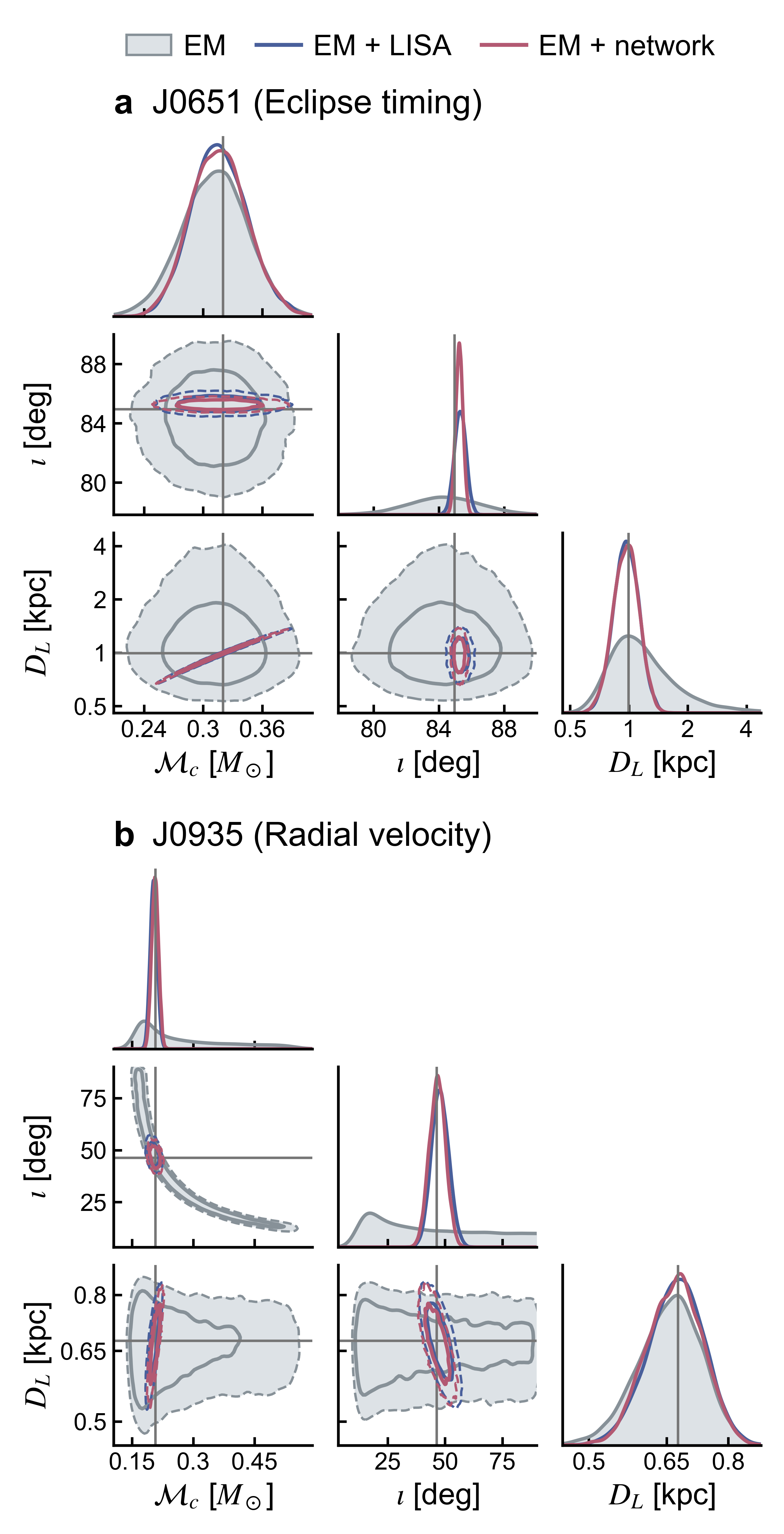}
 \caption{Inner binary parameters under $H_1$ for the companion injection with $P_3=2$~yr and $K=10$~s. (a) shows the eclipsing binary J0651. (b) shows the single-lined RV binary J0935. Gray, blue, and red denote EM, EM + LISA, and EM + network, respectively. Diagonal panels show marginal posteriors, and solid and dashed contours below the diagonal enclose 68\% and 95\% of the joint posteriors, respectively. Thin gray lines mark the inner binary parameters used to generate the GW data. Distance is shown in kpc on a logarithmic scale.}
 \label{fig:inner_constraints}
\end{figure}

The amplitude of the GW response depends on the chirp mass, distance, and inclination of the inner binary~\citep{Shah2014WhiteDwarfParameters}.
Joint EM and GW measurements can therefore narrow the range of binary parameters allowed by EM data alone~\citep{Johnson2023MultimessengerInference}.
We examine the resulting constraints for the eclipsing binary J0651 and the single-lined binary J0935.
For the injection with $P_3=2$~yr and $K=10$~s, Figure~\ref{fig:inner_constraints} compares the posteriors for chirp mass, inclination, and distance under $H_1$ using EM alone, EM + LISA, and EM + network.

For J0651 in Fig.~\ref{fig:inner_constraints} (a), adding LISA reduces the high-distance tail of the EM posterior.
The upper end of the central 68\% distance interval drops from 1.726~kpc with EM alone to 1.123~kpc with EM + LISA and changes little with the full network.
The inclination interval has a width of $4.30^\circ$ with EM alone and narrows to $0.71^\circ$ with EM + LISA and $0.44^\circ$ with EM + network.
The marginal chirp-mass distributions largely overlap.
In the chirp-mass--distance plane, the GW data confine the joint posterior to a narrow band with a positive slope.
At fixed frequency, a larger chirp mass requires a greater distance to reproduce the same strain amplitude in Eq.~\eqref{eq:strain_amplitude}.
The GW data therefore restrict the distances compatible with a given chirp mass even though the marginal mass interval changes little.

For J0935, lower inclinations are associated with larger chirp masses in the EM posterior, giving the curved band in Fig.~\ref{fig:inner_constraints} (b).
A single-lined RV curve measures the projected orbital speed, so a range of masses and inclinations can reproduce the observed RV amplitude.
Adding LISA confines the posterior to a short segment of this band near $\iota=48^\circ$ and $\mathcal M_c=0.20\,M_\odot$.
Adding Taiji and TianQin reduces the inclination interval width from $7.53^\circ$ to $7.02^\circ$, while the chirp-mass interval retains nearly the same width.
Relative to EM alone, incorporating the full network reduces the widths of the central 68\% intervals for inclination and chirp mass by approximately 87.2\% and 92.6\%, respectively.
The width of the distance interval decreases by only 11\%, consistent with the substantial overlap of the three distance distributions in Fig.~\ref{fig:inner_constraints} (b).
Similar gains persist for the zero-delay injection.
Under the isolated-binary model, adding the network to the EM data narrows the central 68\% credible intervals for inclination and chirp mass by about 87\% and 93\%, respectively.

Adding GW data tightens the EM constraints on the inner-binary inclination.
For J0651, the eclipses already favor a nearly edge-on orbit, and the GW amplitude also narrows the range of distances compatible with a given chirp mass.
For J0935, the joint data restrict the range of chirp masses and inclinations that can reproduce the single-lined RV curve.
For the same companion injection, the joint data strongly favor a third body for J0651 and provide little evidence for one in J0935, as shown in Fig.~\ref{fig:companion_evidence} (a).
With the addition of GW observations, the inner-binary parameters can be measured more precisely even when the phase modulation is too weak to establish the presence of a companion.

\section{Discussion and Conclusions}
\label{sec:discussion}

The archival eclipse times and RVs slightly favor the isolated-binary model for all six DWDs, but leave room for companions whose orbital motion could be measured with GWs.
An outer period of two years and a delay semi-amplitude of 10~s are consistent with the archival eclipse times or radial velocities used in the fit at the phase selected for each source.
When this modulation is injected into four years of simulated LISA data, the joint EM and GW analysis strongly favors a companion for the three eclipse-timing targets.
Adding Taiji and TianQin strengthens the evidence for all three, while neither detector configuration provides sufficient evidence for the injected companions around the three RV targets.

These results suggest a way to select targets for a GW companion search before space-based GW data become available.
Archival measurements constrain the delays that remain plausible at a given outer period.
The expected GW frequency and SNR of each binary then help determine whether those delays could be measured.
A given delay produces a larger phase shift at higher GW frequencies.
If the observations cover only a short arc of the outer orbit, the fitted binary frequency and its derivative can absorb much of that shift.
Among orbits allowed by the EM data, those with a larger residual SNR after this fit are better candidates for a full Bayesian search.

Even when the GW phase provides little evidence for a companion, the GW amplitude can still constrain the inner binary.
For J0935, the single-lined RVs constrain the projected orbital speed but allow a broad range of masses and inclinations.
In our forecast, the GW amplitude restricts the chirp mass and inclination to a smaller part of that range, even though the evidence for the companion remains weak.

In future work, we plan to extend the Bayesian analysis to a wider range of outer periods and delay amplitudes consistent with the archival EM measurements.
At each period and delay, the planned injections will sample the outer phases allowed by the EM data and use independent GW noise realizations.
This will allow us to estimate, for each binary, the probability that a companion with a given orbit would be identified with LISA or with the full detector network.
As additional eclipse times and RV measurements extend the observational baseline, these forecasts can be updated to reflect the tighter EM constraints.

\begin{acknowledgments}
This work was supported by the National Natural Science Foundation of China (Grants No. 125B2102, No. 12575072, and No. 12547101) and the Fundamental Research Funds for the Central Universities Project (Grant No. 2024IAIS-ZD009).

\end{acknowledgments}

\section*{Data Availability}
Published eclipse times are available from \citet{Hermes2012RapidOrbitalDecay,Burdge2019OrbitalDecay,Antipin2025OrbitalDecay}, and RVs from \citet{Brown2020ELMBinaries,Brown2020DoubleHeliumBinary,Brown2022ELMSample}.
The \href{https://gtc.sdc.cab.inta-csic.es/gtc/}{GTC Archive} provides the HiPERCAM light curves for J1539 (GTC48-19A), J0651 (GTC18-18B), and J0538 (GTC01-18AGHIP).
The J2322 Keck I/LRIS spectra are available from \href{https://koa.ipac.caltech.edu/}{KOA} (N099, 2020 October 20 UT)~\citep{Barrientos2025LISASources}.
The J1539 JWST data are available from \href{https://doi.org/10.17909/4z21-zv42}{MAST} (program~1666) and the J1239 GMOS images from the \href{https://archive.gemini.edu/}{Gemini Observatory Archive} (GS-2021A-DD-108).
The GTC Archive at CAB (CSIC--INTA) is part of the SVO, funded by MCIN/AEI under grant PID2023-146210NB-I00.

\bibliographystyle{aasjournalv7.1}
\bibliography{references}
\end{document}